\documentclass[aps,twocolumn,showpacs,superscriptaddress,citeautoscript,prl,floatfix,10pt]{revtex4-2}

\usepackage{ulem}
\usepackage{bm}
\usepackage{graphicx}
\usepackage{amsmath,amssymb}
\usepackage{amsfonts}
\usepackage{color}
\usepackage{siunitx}
\usepackage{hyperref}
\usepackage{cleveref}

\newif\ifarXiv
\arXivtrue 
\ifarXiv
    \usepackage{pdfpages} % include pdfs
    \usepackage{pgffor} % for loops
    \usepackage{xr} % referencing the supplement
    \makeatletter
    \AtBeginDocument{\let\LS@rot\@undefined}
    \makeatother
    \def\supplementfilename{supplemental}
    \IfFileExists{\supplementfilename.aux}{\externaldocument[supp:]{\supplementfilename}}{}
    \pdfximage{\supplementfilename.pdf}
    \def\numbersupplementpages{\the\pdflastximagepages}
    \def\supplementfilename{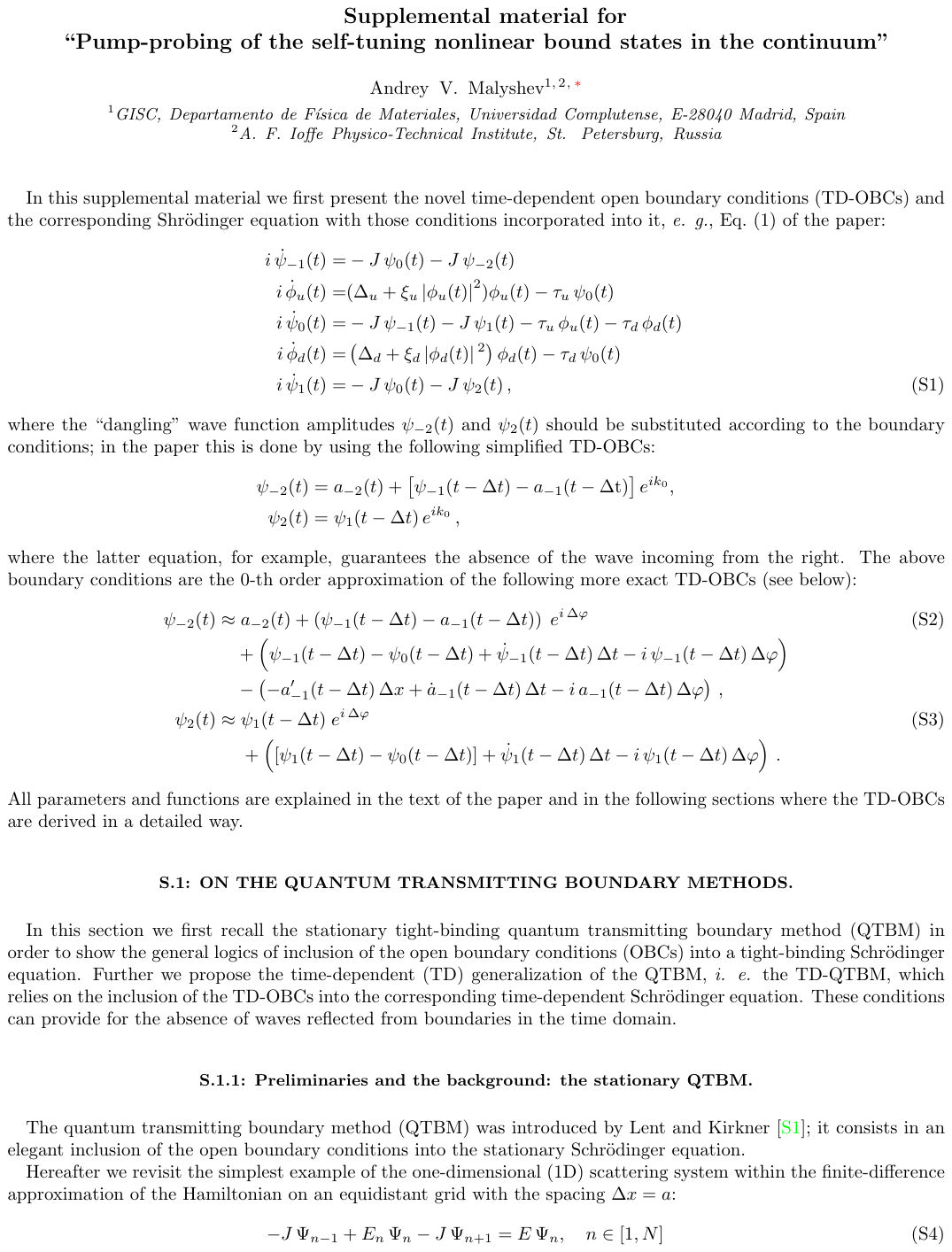}
\fi

\definecolor{Red}{rgb}{0.9,0.3,0.3}

\newcommand{\revisions}[1]{#1}

\begin{document}

\title{Pump-probing of the self-tuning nonlinear bound states in the continuum}

\author{Andrey V. Malyshev}
\email[Corresponding author: ]{a.malyshev@fis.ucm.es}
\affiliation{GISC, Departamento de F\'{\i}sica de Materiales, Universidad Complutense, E-28040 Madrid, Spain}
\affiliation{A. F. Ioffe Physico-Technical Institute, St. Petersburg, Russia}

\begin{abstract}

We show that the pump-probe technique can be used for the dynamical creation and destruction of self-tuned bound states in the continuum (ST-BICs). To this end we address the inelastic scattering of wave packets by a pair of nonlinear Kerr-like defect states. Under the pump pulse excitation such states can self-adjust and evolve asymptotically into a stationary ideal ST-BIC protected by symmetry. We present the necessary conditions for the dynamical ST-BIC creation and discuss criteria of their formation. It is demonstrated also that the information stored in a BIC can be read out by a secondary weak probe pulse, which opens new possible perspectives for further developments and applications. 

\end{abstract}

\maketitle

Put forward initially as a sheer quantum mechanical concept~\cite{Neumann1929}, bound states in the continuum (BICs) have been widely studied across many different fields of physics (see {\it e. g.} reviews~\cite{Hsu2016,Koshelev2021,Reva2026} and references therein) and physical systems including hydrodynamic~\cite{McIver1996, Linton2007, Euve2023a}, acoustic~\cite{Lyapina2015, Huang2020, Huang2021, Deriy2022, Yin2024}, electromagnetic~\cite{Bulgakov2008, Martinica2008, Plotnik2011, Molina2012, Corrielli2013, Hsu2013, Weimann2013, Monticone2014, Yang2014, Zhen2014, Vicencio2015, Mukherjee2015, Rivera2016, Gomis-Bresco2017, Azzam2018, Cerjan2019, Azzam2021, Song2023, Pinto2024, Legon2025, Martinez2025}, topological~\cite{Yang2013, Xiao2017, Takeichi2019, Cerjan2020, Benalcazar2020, Li2020, Rivero2023, Liu2023b, Wang2023, Wang2024, Dong2025, Yin2025, Dunkan2026}, etc., and have evolved into systems with numerous applications, such as narrow-band filters, highly sensitive sensors, low-threshold lasers, light trapping etc.~\cite{Hwang2021, Yang2021, Mohamed2022, Hwang2022, Liu2023,Hayran2021}. The key characteristic of an ideal/true BIC is its complete decoupling from the continuum spectrum states, which makes any interaction with it or its sheer excitation a challenging task. One way to circumvent these complications is to use nonlinear effects (see, for example,  Refs.~\cite{Miroshnichenko2005,Bulgakov2009,Bulgakov2010}). However, in the vast majority of the previous studies the stationary excitation have been considered (within the standard scattering scheme of incoming, transmitted and reflected waves). Here we address an alternative -- the excitation of BICs by pump pulses -- and argue that the dynamical excitation is fundamentally different, offering novel perspectives. In this paper we focus on one of them: the dynamical self-tuning of nonlinear Kerr-like defect states and their evolution into ideal BICs protected by symmetry. We show also that the information stored in such ideal BICs can be readout by scattering weak probe pulses.

\begin{figure}[tb]
    \centering
    \includegraphics[width=\linewidth]{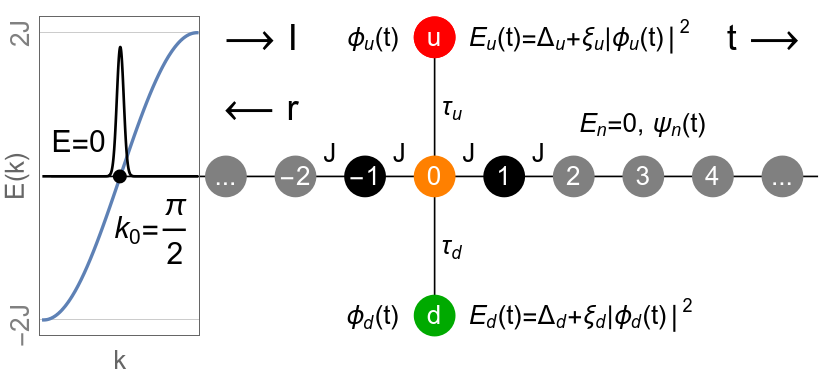}
    \caption{Schematic representation of the system: the horizontal chain of sites represents an infinite propagation channel while the upper red and lower green sites represent two defects/quantum dots. The inset on the left shows the dispersion relation $E(k)$ in the channel and the excitation pulse schematically. States and parameters are described in the text.}
    \label{fig:1}
\end{figure}

The model system is shown schematically in Fig.~\ref{fig:1}: a propagation channel is modeled by a regular 1D chain of sites (with unit spacing $a=1$ and unit nearest-neighbor coupling $J=1$), $E_n=0$ and $\psi_n(t)$ are the onsite energy and wave function of the $n$-th channel site. The $0$-th site is coupled to two side "defect" sites or quantum dots (QDs) whose energies $E_{u,d}(t)$ depend on their current states $\phi_{u,d}(t)$. We consider the Kerr-like nonlinearity: $E_{u,d}(t)=\Delta_{u,d}+\xi_{u,d}\,|\phi_{u,d}(t)|^2$ which is relevant, for example, for optical systems where $\xi_{u,d}$ characterizes the cubic optical response, or for electronic systems if the dynamical electrical charging of QDs is taken into account. 
% In the latter case $\xi_{u,d}=e^2/C_{u,d}$, $e$ being the electron charge and $C_{u,d}$ -- capacitances of the QDs. 
As we argue below the relationship between the nonlinearities $\xi_{u}$ and $\xi_{d}$ is one of the key ingredients that control the self-tuning; their magnitudes can be estimated for relevant optical or electronic QD-based systems as $\xi_{u,d}/J\lesssim 0.1$. %\footnote{Estimate}. 
The bare on-site defect energies $\Delta_u>\Delta_d$ (chosen in such a way for clarity and without loss of generality) characterize the crucial initial asymmetry between the QDs, while their couplings to the 0-th channel site is taken to be equal to unity for simplicity: $\tau_d=\tau_u=\tau=1$.
We consider excitation of the system by wave packets centered at $k_0=\pi/2$, {\it i. e.} at the center of the channel energy band $E(k)=-2J\,\cos{k}$ where the dispersion is close to linear. If the packet is narrow enough in the $k$-space the pulse propagation is almost non-dispersive (which resembles the linear electromagnetic wave propagation). In such a case the following time-dependent Schrodinger equations can be solved to simulate the system dynamics ($\hbar=1$ hereafter):
\begin{align}
\nonumber
i \,%\hbar 
\dot \psi_{-1}(t)=&-J\, \psi_0(t) -J\, a_{-2}(t) - \\ \nonumber 
&-J\,\bigl[\psi_{-1}(t-\Delta t)-a_{-1}(t-\text{$\Delta $t})\bigr]\,e^{i  k_0}
\\ \nonumber
i \,%\hbar  
\dot \phi_u(t)=&(\Delta_u+\xi_u \left| \phi_u(t)\right|^2)\phi_u(t) -\tau_u \, \psi_0(t)\\ \nonumber
i \,%\hbar 
\dot \psi_0(t)=&-J \,\psi_{-1}(t)-J \,\psi_1(t)-\tau_u \, \phi_u(t)-\tau_d \, \phi_d(t)\; \\ \nonumber
i \,%\hbar 
\dot \phi_d(t)=&\left(\Delta_d+\xi_d \left| \phi_d(t)\right| {}^2\right)\phi_d(t) -\tau_d \, \psi_0(t)\\
i \,%\hbar 
\dot \psi_1(t)=&-J\, \psi_0(t)-J \, \psi_1(t-\Delta t)\,e^{i k_0}\,,
\label{equ}
\end{align}
where $\Delta t=a/v_0=1/2$ is the time delay, $v_0=2\,J$ is the packet group velocity, and $a_n(t)$ is the known incident wave packet at site $n$ and time $t$. The above system is the Schrodinger equation with  open boundary conditions incorporated into the Hamiltonian  as in the {\it stationary} quantum transmitting boundary method \revisions{(QTBM).\cite{Lent1990}} Eq.~(\ref{equ}) is therefore the {\it time dependent} version of the latter: TD-QTBM. The results presented below are in good agreement with the standard calculations based on a "full" system of equations for a long channel with $n\in[-1000,1000]$. However, the TD-QTBM is much more efficient as the set of equations is greatly reduced; the method will be discussed thoroughly elsewhere (the most essential details on the TD-QTBM 
%and other results presented below 
can be found in the Supplemental Material \cite{SM}). 

\begin{figure}[tb]
    \centering
    \includegraphics[width=\linewidth]{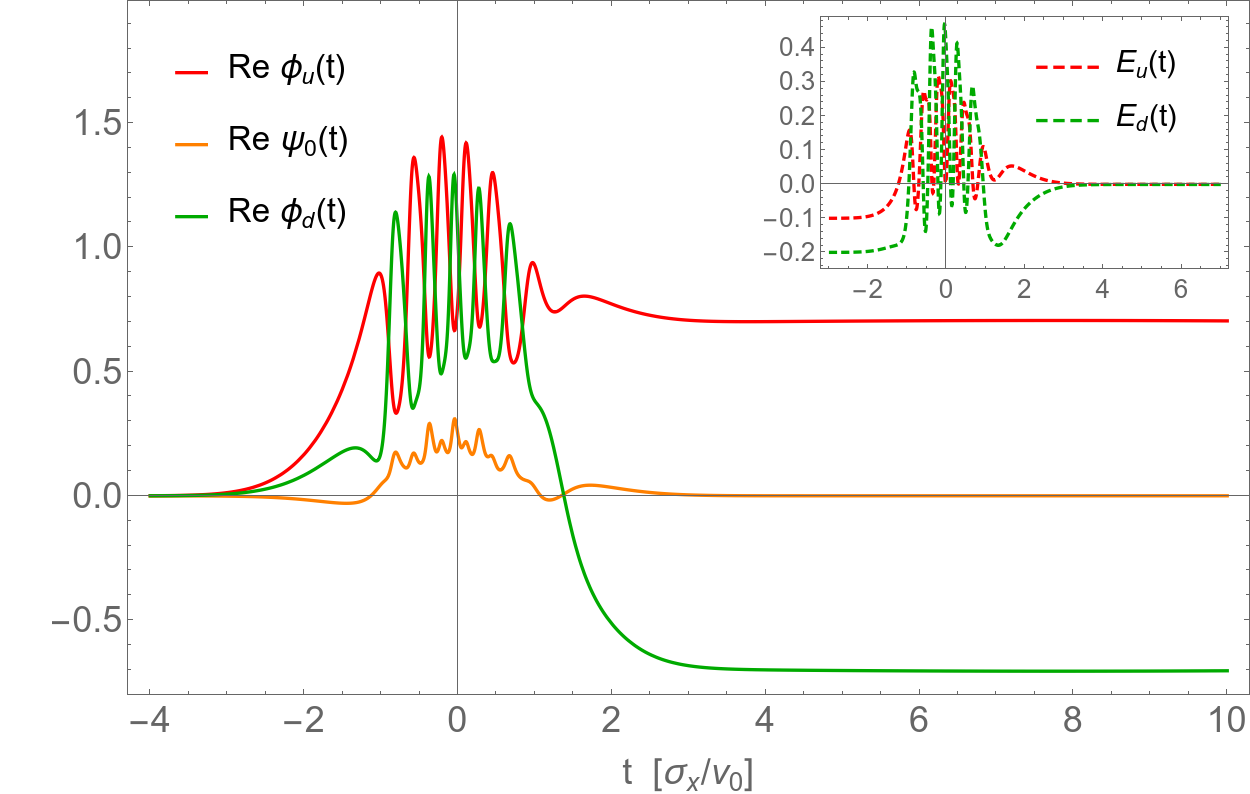}
    \caption{Dynamics of the real parts of the indicated wave functions and QD energies (in the inset). The results are obtained for the following set of parameters: 
    $\Delta_d=-0.2$, $\Delta_u=-0.1$, $\xi_d=0.4$, $\xi_u=0.2$, $A_0=1$, $\sigma_x=100.8$, $n_0=-498\approx-5\sigma_x$.
    }
    \label{fig:Psi}
\end{figure}

Hereafter, we consider scattering of Gaussian wave packets incident from the left and given by: $a_n(t)=A_0\,\exp{[-(n-n_0-v_0\,t)^2/(2\,\sigma_x^2)+i\,k_0\,n]}$ with the amplitude $A_0$, the standard deviation $\sigma_x$ and the initial position $n_0<0$ ($|n_0|\gg\sigma_x$). Figure~\ref{fig:Psi} demonstrates the dynamics of an inelastic pulse scattering and evolution of the system state into a BIC. The main panel shows the real parts of the most relevant amplitudes $\phi_{u,d}(t)$ and $\psi_0(t)$ while the inset shows the dynamics of the QD energies $E_{u,d}(t)$. In what follows the time in all figures is in units of $\sigma_x/v_0$ while the time origin corresponds to the instant when the pulse maximum is at the 0-th site ({\it i. e.} at the defects' position). As can be seen from the figure, during the pulse scattering phase (for $-4\,\sigma_x/v_0\lesssim t \lesssim 4\,\sigma_x/v_0$ here) both populations and energies of the QD states vary in a complicated way; energy variations result in the states becoming either more resonant or more disconnected from the channel modes, constituting partially the self-tuning process. In the after-scattering phase, {\it i. e.} when $a_0(t)\approx0$ (for $t \gtrsim 4\,\sigma_x/v_0$ in the considered case), the system can  evolve asymptotically into an anti-symmetric BIC protected by symmetry, characterized by the following  relationships among QDs states and parameters:
\begin{align}
\nonumber
  \phi_d(t) = -\phi_u(t), \;\; \psi_{0,\pm 1}(t) \to 0, \;\; |\phi_{u,d}(t)| &\to \Phi_B > 0, \quad \\
  \epsilon_{u,d} \equiv \Delta_{u,d} + \xi_{u,d} \, |\phi_{u,d}(t)|^2, \quad\quad\; \epsilon_{u,d} &\to \epsilon_B,
\label{eq:epsilon}
\end{align}
where the asymptotic defect states' amplitude magnitude  $\Phi_B$ and their energy $\epsilon_B$ are some constants, which implies that the created ST-BIC is stationary (the notation $\epsilon_{u,d}$ is used for the after-scattering defect energies from now on). 
Fig.~\ref{fig:Psi} demonstrates qualitatively such an evolution of the ST-BIC: in the after-scattering phase the QD energies tend to the same constant value, while the QD wave functions have opposite signs: $\phi_{d}(t)=-\phi_u(t)$. 
%, resembling the atomic $P$ orbital. 
Given that $|\phi_{u,d}(t)|^2\neq 0$, the scattering is inelastic: the transmission and reflection coefficients don't add up to unity (not shown here) because some of the probability density is asymptotically stored in the created BIC. 

We point out here that the self-tuning process is essentially nonlinear and {\it dynamical} but the final result can be a {\it stationary} BIC. The latter is strictly speaking impossible to create in the traditional linear and/or stationary excitation regimes (without external interferences, such as some symmetry breaking, rendering the state a quasi-BIC). We note also that such an ST-BIC is an {\it eigenstate} of the asymptotic self-adjusted stationary system.

Hereafter, we address the after-scattering phase. To analyze the self-tuning process we proceed by solving the system of Eqs~(\ref{equ}) with $a_n(t)=0$; after some algebra the following approximate solution can be obtained: 
\begin{align}
\label{eq:assol}
\phi_d&=-\phi_u\,e^{i\,\varphi},\;\;
\psi_0=\alpha\,\phi_u,\;\;
\psi_{\pm1}\approx
\left(i+\frac{\Omega}{2\,J}\right)\,\psi_0,\;
\nonumber
\\
\varphi&\approx\arcsin\frac{J\Delta}{\tau^2},\;\;
\alpha\approx\frac{\Delta\,e^{i\,\varphi/2}}{2\,\tau\cos{(\varphi/2)}},\;\;
\Omega\equiv\frac{\epsilon_u+\epsilon_d}{2},\;
\\
\phi_u&\approx\Phi_S\,e^{-i\,\Omega\,t-\gamma\,t},\;\;
\Delta\equiv\epsilon_u-\epsilon_d,\;\;\;
\dot{(\gamma\,t)}=\tau\,\mathrm{Im}\,\alpha,\;
\nonumber
\end{align}
where the key parameters $\Phi_S$ and $\Delta$ are the upper QD wave function reference amplitude ($\Phi_S=\phi_u(t=t_S)$) and the QD energy difference, respectively (from now on, we use the reference after-scattering time $t_S$ as the time origin in further analytical formulas). The wave function decrement $\gamma$ is the smallest parameter in Eqs~(\ref{eq:assol}): $\gamma={\cal{O}}(\Delta^2)$. As discussed above the energy difference $\Delta$ goes to zero as the state evolves into a BIC. Parameters in Eqs~(\ref{eq:assol}) depend on time but, as a straightforward analysis shows, their derivatives are higher-order terms in $\Delta$ and can be neglected to obtain the above equations, with the exception of the last one in which we keep $\dot\gamma$, so that the solution is valid in a much wider time range (as shown below). In the asymptotics $\dot\gamma$ can also be neglected and the last equation transform into $\gamma=\tau\,\mathrm{Im}\,\alpha$, so the QD states are asymptotically {\it quasi} stationary and generally leaky with the quality factor $Q=\Omega/2\gamma\approx 2\tau^2\Omega/(J\Delta^2)$. The $Q$-factor tends to infinity as $\Delta$ goes to zero, {\it i. e.} when the system state converges to the stationary BIC.

The key condition for the ST-BIC formation is the equality of the asymptotic self-tuned energies $\epsilon_{u}=\epsilon_{d}$ (or equivalently $\Delta=0$), which determines the {\it minimum} threshold for the magnitude of the QD wave function amplitude $|\Phi_S|$ after the scattering: 
\begin{equation}
|\Phi_S|^2\geq|\Phi_B|^2=\frac{\Delta_u-\Delta_d}{\xi_d-\xi_u}>0.
\label{eq:PhiS}
\end{equation}

\begin{figure}[tb]
    \centering
    \includegraphics[width=\linewidth]{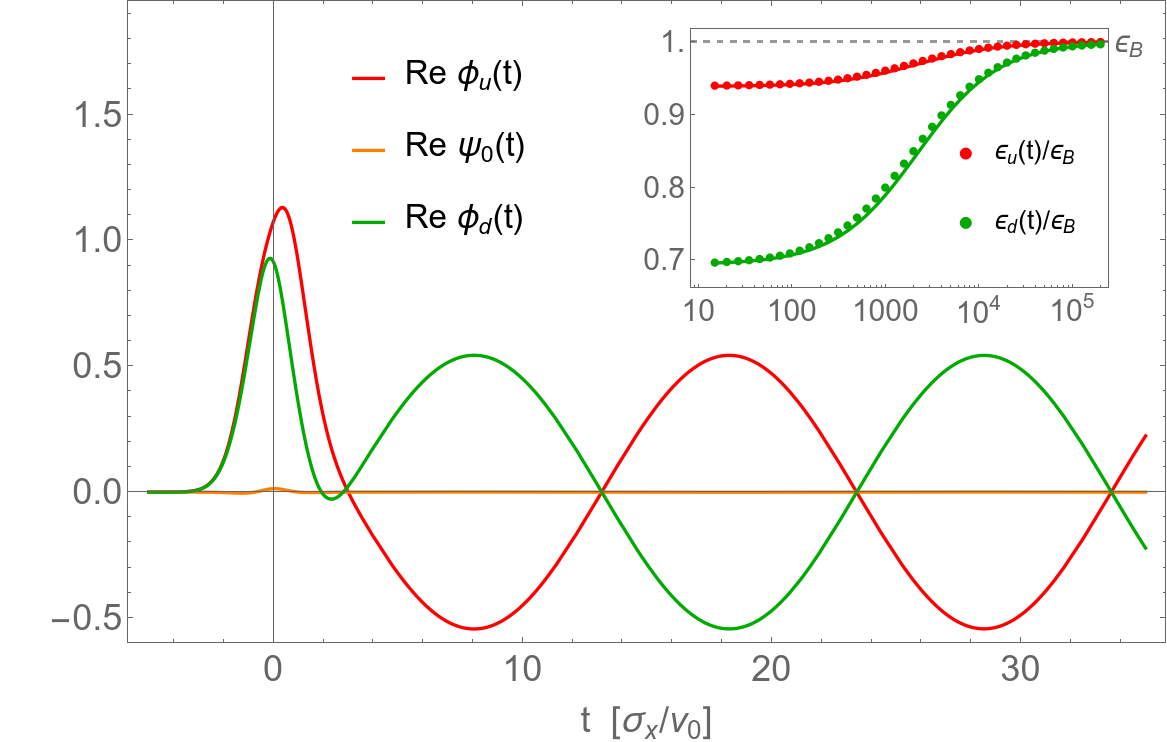}
    \caption{Dynamics of the real parts of the wave functions indicated in the plot and calculated for the parameters: $\Delta_d=-0.02$, $\Delta_u=-0.01$, $\xi_d=0.05$, $\xi_u=0.01$, $\sigma_x=100$. The inset shows the time dependencies of the renormalised defect energies after scattering: dots are numerical results while solid lines are the analytical ones given by Eqs.~(\ref{eq:epsilon}, \ref{eq:assol}, \ref{eq:gamma}).
    }
    \label{fig:Psi2}
\end{figure}
The positiveness of the latter fraction imposes two {\it necessary} conditions for the ST-BIC formation: (i) an initial asymmetry in the system: $\Delta_0\equiv\Delta_u-\Delta_d>0$ and (ii) the nonlinearity of the lower energy state being greater than that of the higher: $\xi_d>\xi_u$, in which case the lower state {\it can} converge to the same asymptotic energy $\epsilon_B$ as the higher one: 
\begin{equation}
\epsilon_{u,d}\to\epsilon_B=\frac{\Delta_u\xi_d-\Delta_d\xi_u}{\xi_d-\xi_u}\equiv\Omega_B.
\label{epsinf}
\end{equation}
%At each time $t$ 
Eqs~(\ref{eq:assol}) is a set of nonlinear equations for the time-dependent system parameters that admits multiple solutions depending on the after-scattering conditions. In particular, the decrement $\gamma$ can asymptotically converge to either zero or a constant. In the former case the following approximate solution of Eqs.~(\ref{eq:assol}) can be obtained provided that $\rho\equiv|\Phi_S/\Phi_B|^2>1$:
\begin{eqnarray}
\gamma(t)=\frac{\ln{\rho}}{2\,t}-\frac{1}{2\,t}\;\frac{1}{2\,\gamma_0\,t+C}, \;\;
%\rho=\left|\frac{\Phi_S}{\Phi_B}\right|^2>1,
\frac{1}{C}=\ln{\frac{\Delta_0-\Delta_S}{\Delta_0}}
\label{eq:gamma}
\end{eqnarray}
where $C>0$ is the integration constant of the last differential equation from Eqs.~(\ref{eq:assol}) and $\Delta_S=\Delta(t_S)<0$ is the QD energy difference at the reference time $t_S$; $\Delta_S$ should be matched with its calculated value in order to compare to the numerical results. The latter solution gives the following asymptotic limits for parameters and functions from Eqs.~(\ref{eq:assol}):
\begin{eqnarray}
\alpha,\varphi,\gamma,\Delta\to 0,\;
\psi_{0,\pm 1} \to 0,\;
\phi_{u,d}\to\pm|\Phi_B|\,e^{-i\,\Omega_B\,t},\,
\label{eq:ass}
\end{eqnarray}
(where the overall irrelevant phase of $\phi_{u}$ is omitted). The above limits correspond to the {\it stationary} totally anti-symmetric BIC which results from the self-tuning process, provided that sufficient probability density was stored during the scattering, {\it i. e.} $|\Phi_S|>|\Phi_B|$. Another important consequence of Eq.~(\ref{eq:gamma}) is that the decrement $\gamma(t)$ decays hyperbolically, so that the BIC is forming slowly, which can potentially protect it from destruction by external factors (such a slow convergence is also the reason for not neglecting $\dot\gamma$ in the last equation of Eqs.~\ref{eq:assol}). 

Fig.~\ref{fig:Psi2} demonstrates the ST-BIC formation process: the inset shows that the QD energies are converging very slowly to the limit $\epsilon_B$ (mind the extended range of the time axis of the inset). Dots give the numerical results while solid lines of the same color -- the analytical ones given by Eqs.~(\ref{eq:assol}, \ref{eq:gamma}) in which $\Delta_S$ was matched to its numerical value at $t_S\approx 20\,\sigma_x/v_0$. Analytical results are in very good agreement with the numerical ones within the whole range of the after-scattering phase. The main panel shows the QD wavefunctions $\phi_{u,d}$ which oscillate in antiphase with the corresponding frequency $\Omega$ after the scattering. The slow change of the frequency can not be perceived at the time range of the main panel but both $\Omega$ and all other parameters and functions have also been confirmed to be in very good agreement with the analytical predictions given by Eqs.~(\ref{eq:assol}, \ref{eq:gamma}). 

On the other hand, if $|\Phi_S|<|\Phi_B|$ ({\it i. e.}, $\rho<1$) the after-scattering system dynamics is completely different: the decrement $\gamma$ converges to a constant, yielding the following asymptotic solution:
\begin{eqnarray}
\gamma(t)=\gamma_0+\frac{\ln\left(2\,\rho\,e^{-2\,\gamma_0\,t}+C_1\right)}{2\,t},\quad C_1=1-2\,\rho, 
\label{eq:gamma0}
\end{eqnarray}
which is valid if $2\,\rho\ll 1$ at the reference time $t_S$. Thus, if $|\Phi_S|<|\Phi_B|$, not enough amplitude is stored in the QD states after the scattering, so that QD states decay asymptotically to zero: $\phi_{u,d}(t)\propto \exp{(-\gamma_0\,t)}$ and the scattering is {\it elastic}. Probability density is {\it not} stored asymptotically in the system in such a case. 
\begin{figure}[tb]
    \centering
    \includegraphics[width=\linewidth]{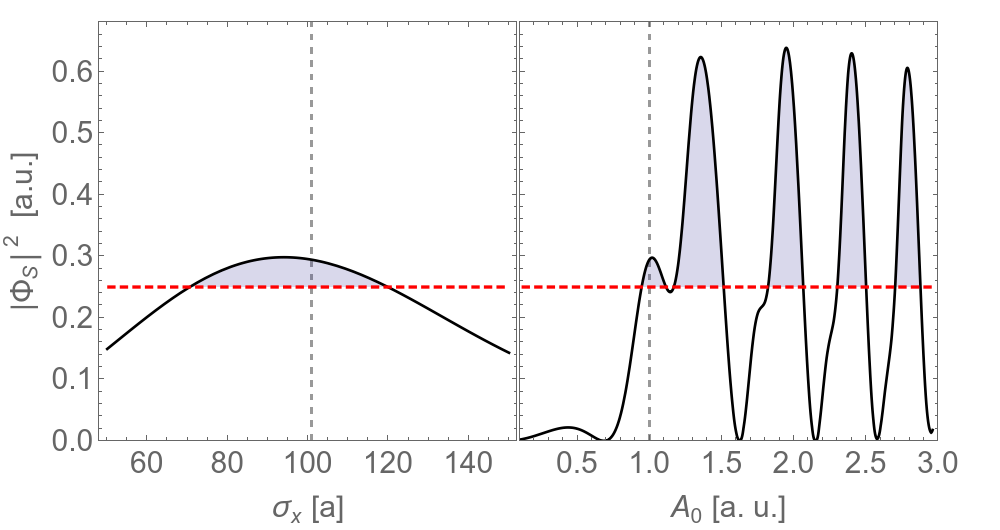}
    \caption{The QD wavefunction amplitude $|\Phi_S|^2\equiv|\phi_u(t_S)|^2$ after the pulse scattering as a function of the pulse width $\sigma_x$ (left panel) and amplitude $A_0$ (right panel), other parameters are as in Fig.~\ref{fig:Psi2}. Horizontal dashed lines mark the threshold value $|\Phi_B|^2$, vertical dashed lines give the parameter values of Fig.~\ref{fig:Psi2}; shaded areas highlight the regions of the ST-BIC formation. 
    }
    \label{fig:Phi0}
\end{figure}

Therefore, the determining parameter for the BIC formation (provide that all above mentioned criteria are satisfied) is the after-scattering amplitude $\Phi_S$. The latter results from a complicated transient nonlinear system dynamics (see {\it e. g.} Fig~\ref{fig:Psi} at $t\lesssim 4\,\sigma_x/v_0$); for which reason $\Phi_S$ can hardly be estimated in a simple way. It turns out to be sensitive, in particular, to the pulse shape, duration and amplitude. To give an example of such dependencies we plot in Fig.~\ref{fig:Phi0} the key after-scattering magnitude $|\Phi_S|^2$ as a function of the pulse width $\sigma_x$ and amplitude $A_0$. Shaded areas are regions where $|\Phi_S|>|\Phi_B|$ and the BIC is formed asymptotically. Fig.~\ref{fig:Psi} demonstrates that pulse parameters can be chosen within certain ranges in such a way that the system state evolves asymptotically into a BIC after the pump pulse scattering. However, discussions of the general strategies of pulse characteristics choices go far beyond the scope of this paper; here we demonstrate the sheer possibility of the creation of an ST-BIC by the inelastic pulse scattering. Should the possibility occur, the induced BIC stores information in the form of the wavefunction density.

\begin{figure}[tbp]
    \centering
    \includegraphics[width=\linewidth]{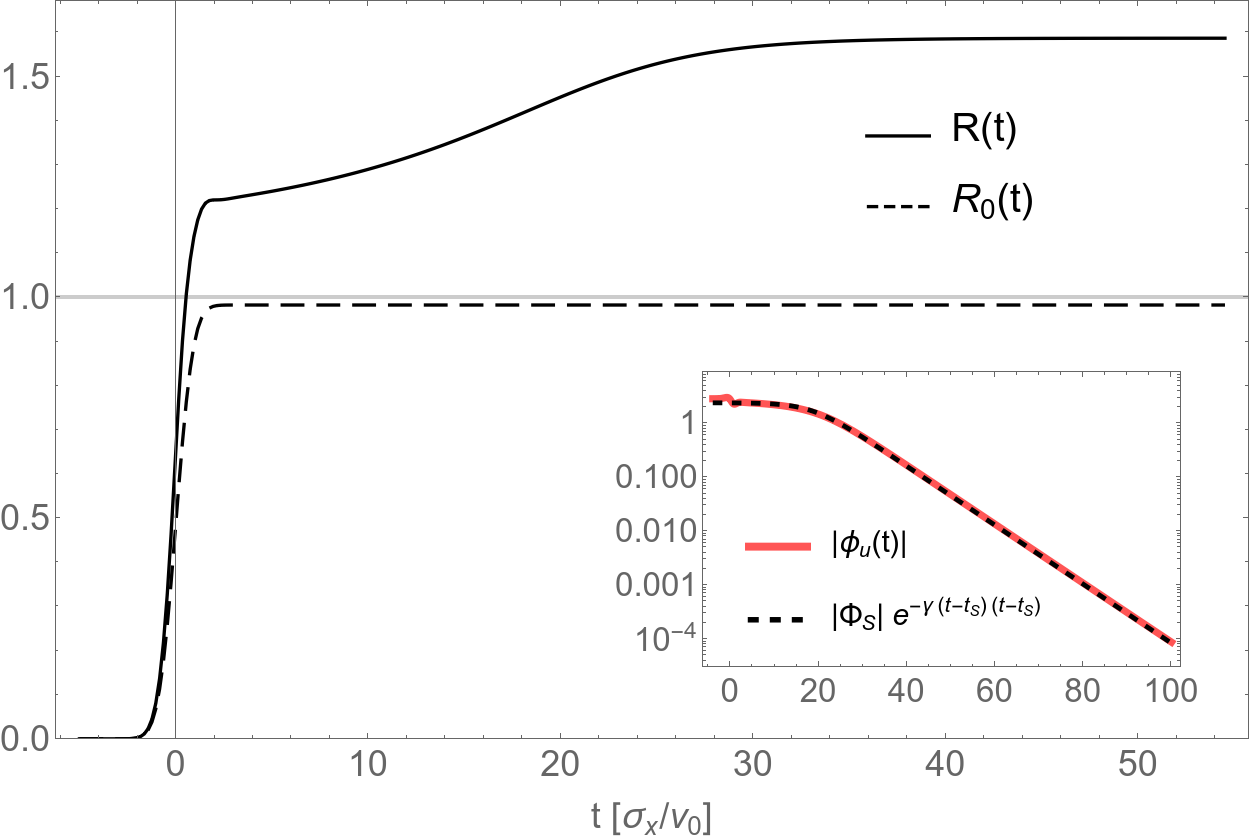}
    \caption{Dynamics of the BIC readout process calculated for the same parameters as in Fig.~\ref{fig:Psi} except for the probe pulse amplitude $A_0=0.075$. The description of the main panel is in the text. 
    Inset: solid red line -- the numerical dynamics of the wavefunction magnitude $|\psi_u(t)|$, dashed line -- the analytical result given by Eqs.~(\ref{eq:assol}, \ref{eq:gamma0}). 
    }
    \label{fig:Readout}
\end{figure}

Finally, we address possibilities of the stored information readout which can be done, for example, by the traditional method of symmetry breaking by an external field, {\it e. g.} by adjusting the energies $\Delta_{u,d}$. Here we propose an alternative readout technique based on the scattering of a secondary weak "probe" pulse. Given that the dynamics of the ST-BIC is determined by the wavefunction amplitude ratio $|\Phi_S/\Phi_B|$, the probe pulse can perturb the BIC (previously created by the pump pulse) in such a way that after the probe pulse scattering the ratio becomes less than unity and the BIC starts to decay according to Eqs.~(\ref{eq:assol}, \ref{eq:gamma0}) releasing the stored information into the channel. The readout process dynamics is demonstrated in Fig.~\ref{fig:Readout} where we plot the reflection function:
\begin{align}
R(t)=\frac{|j_R(t)|}{j_0},&\;\; j_R(t)=\frac{2Ja}{\hbar}\,%{\mathrm{Im}}
\Im\int_{0}^{t}r^{\ast}_{-1}(t^\prime)\,r_{0}(t^\prime)\,d t^\prime
\label{R}
\end{align}
where $r_n(t)=\psi_{n}(t)-a_{n}(t)$ is the reflected wave at the site $n\leq 0$ and $j_0\approx A_0^2\,\sqrt{\pi}\sigma_x$ is the total incoming probability flux. Thus, the function $j_R(t)$ is the time-integrated reflected probability flux (within the tight-binding nearest-neighbor model used here), so that $R(t)$ converges asymptotically to the reflection coefficient. 

In Fig.~\ref{fig:Readout} the dashed black line represents the reference case $R_0(t)$, in which the BIC was not formed previously, {\it i.e.}, the initial conditions for the QD wave functions before the probe pulse scattering are $\phi_{u,d}(t)=0$. As can be seen from the figure, almost all the probe pulse is reflected in this case. The solid line corresponds to the case in which the system has been pumped and the ST-BIC has been formed, so the initial conditions are $\phi_{u,d}(t)=\pm |\Phi_B|\,\exp{(-i\,\Omega_B\,t)}$. As we have argued above the perturbed BIC can start decaying and release wave function density into the channel, resulting in the probe reflection coefficient being grater than unity, which the figure demonstrates clearly. Note that when the reference reflection function $R_0(t)$ saturates (at $t\approx 3\,\sigma_x/v_0$), the readout reflection function $R(t)$ is already about $20\%$ larger than the reference one. Given that the stored amplitude is released symmetrically into the left and right parts of the channel, the transmission coefficient of the probe pulse (not shown here) increases by the factor of about $20$ in the considered case. Such a substantial relative change in the reflection/transmission fluxes can probably be detected experimentally. The inset of Fig.~\ref{fig:Readout} shows the dynamics of the upper QD wavefunction magnitude $|\phi_u(t)|$ being in excellent agreement with the analytical asymptotics given by Eqs.~(\ref{eq:assol}, \ref{eq:gamma0}) in which we matched $\rho$ to its numerical value at $t_S\approx 25\,\sigma_x/v_0$ (where $\rho\approx 0.09$ rendering Eq.~(\ref{eq:gamma0}) valid).

%If the system is electronic, the onsite QD energies $\Delta_{u,d}$ can be typically controlled by gate voltages. Therefore the symmetry of the self-tuned energies can be broken adjusting $\Delta_{u,d}$ by external electric fields; then the BIC will no longer be an eigenstate of the system and it will evolve in time releasing the charge density in the form of a pulse propagating in the channel. These processes are not discussed here for space limitations; they will be addressed thoroughly elsewhere. 

In summary, we have proposed a novel pump-probe approach to creation/destruction of self-tuned nonlinear BICs. To this end the scattering of wave packets by a pair of Kerr-like nonlinear defect states was considered. We have demonstrated that such an essentially {\it dynamic} process can result in the emergence of the asymptotically {\it stationary} ideal BICs protected by symmetry. Their formation is a self-tuning process in which the state energies and wave functions evolve in a self-consistent way towards an ST-BIC. The necessary criteria of the emergence of the ST-BICs have been proposed; these impose simple relationships on the system parameters, which can be useful for experimental realizations. We obtained analytical asymptotic solutions describing the ST-BIC dynamics and discussed more subtle condition of ST-BIC creation in terms of the defect wave function amplitude after scattering. It was argued that although the latter turns up to be sensitive to the pump pulse width and amplitude, there are whole ranges of these parameters within which ST-BICs can be created. Information readout was addressed within the novel probe pulse inelastic scattering scenario. We have demonstrated that the stored information can be readout by scattering a secondary weak probe pulse whose reflection and transmission coefficients can be substantially greater than unity, potentially making such a readout easily measurable. Finally, we would like to note that the self-tuning property is apparently advantageous for experiments, also, the considered Kerr-type nonlinearity is quite common, which suggests that the proposed pump-probe technique of the ideal BIC creation/destruction can be further studied and observed in a variety of systems with possible implications for transport, wave-control phenomena, and other applications.

\begin{acknowledgments}

Work at Madrid has been supported by Agencia Estatal de Investigación (Grant PID2022-136285NB-C31). The author acknowledges useful and/or encouraging discussions with P. A. Orellana and R. P. A. Lima. R. Suris is acknowledged for the crucial initial condition which made the sheer emergence of this work possible.

\end{acknowledgments}

\bibliographystyle{apsrev4-2}

\bibliography{references}

\ifarXiv
    \clearpage
    \onecolumngrid
    \makeatletter
    \@twosidefalse
    \makeatother
    
    

\section*{Supplementary material}

# Supplemental material for “Pump-probing of the self-tuning nonlinear bound states in the continuum”


Andrey V. Malyshev[1,2,*]

[1] *GISC, Departamento de Física de Materiales, Universidad Complutense, E-28040 Madrid, Spain*

[2] *A. F. Ioffe Physico-Technical Institute, St. Petersburg, Russia*


In this supplemental material we first present the novel time-dependent open boundary conditions (TD-OBCs) and the corresponding Shrödinger equation with those conditions incorporated into it, *e. g.*, Eq. (1) of the paper:

$$
\begin{aligned}
i\,\dot{\psi}_{-1}(t) =& -J\,\psi_0(t) - J\,\psi_{-2}(t) \\
i\,\dot{\phi}_u(t) =& (\Delta_u + \xi_u\,|\phi_u(t)|^2)\phi_u(t) - \tau_u\,\psi_0(t) \\
i\,\dot{\psi}_0(t) =& -J\,\psi_{-1}(t) - J\,\psi_1(t) - \tau_u\,\phi_u(t) - \tau_d\,\phi_d(t) \\
i\,\dot{\phi}_d(t) =& \left(\Delta_d + \xi_d\,|\phi_d(t)|^{\,2}\right)\phi_d(t) - \tau_d\,\psi_0(t) \\
i\,\dot{\psi}_1(t) =& -J\,\psi_0(t) - J\,\psi_2(t)\,,
\end{aligned}
\tag{S1}
$$

where the “dangling” wave function amplitudes $\psi_{-2}(t)$ and $\psi_2(t)$ should be substituted according to the boundary conditions; in the paper this is done by using the following simplified TD-OBCs:

$$
\begin{aligned}
\psi_{-2}(t) &= a_{-2}(t) + \left[\psi_{-1}(t-\Delta t) - a_{-1}(t-\Delta \mathrm{t})\right] e^{ik_0}, \\
\psi_2(t) &= \psi_1(t-\Delta t)\,e^{ik_0}\,,
\end{aligned}
$$

where the latter equation, for example, guarantees the absence of the wave incoming from the right. The above boundary conditions are the 0-th order approximation of the following more exact TD-OBCs (see below):

$$
\begin{aligned}
\psi_{-2}(t) \approx\; & a_{-2}(t) + \left(\psi_{-1}(t-\Delta t) - a_{-1}(t-\Delta t)\right)\, e^{i\,\Delta\varphi} \\
& + \left(\psi_{-1}(t-\Delta t) - \psi_0(t-\Delta t) + \dot{\psi}_{-1}(t-\Delta t)\,\Delta t - i\,\psi_{-1}(t-\Delta t)\,\Delta\varphi\right) \\
& - \left(-a'_{-1}(t-\Delta t)\,\Delta x + \dot{a}_{-1}(t-\Delta t)\,\Delta t - i\,a_{-1}(t-\Delta t)\,\Delta\varphi\right)\,,
\end{aligned}
\tag{S2}
$$

$$
\begin{aligned}
\psi_2(t) \approx\; & \psi_1(t-\Delta t)\, e^{i\,\Delta\varphi} \\
& + \left(\left[\psi_1(t-\Delta t) - \psi_0(t-\Delta t)\right] + \dot{\psi}_1(t-\Delta t)\,\Delta t - i\,\psi_1(t-\Delta t)\,\Delta\varphi\right)\,.
\end{aligned}
\tag{S3}
$$

All parameters and functions are explained in the text of the paper and in the following sections where the TD-OBCs are derived in a detailed way.

## S.1: ON THE QUANTUM TRANSMITTING BOUNDARY METHODS.

In this section we first recall the stationary tight-binding quantum transmitting boundary method (QTBM) in order to show the general logics of inclusion of the open boundary conditions (OBCs) into a tight-binding Schrödinger equation. Further we propose the time-dependent (TD) generalization of the QTBM, *i. e.* the TD-QTBM, which relies on the inclusion of the TD-OBCs into the corresponding time-dependent Schrödinger equation. These conditions can provide for the absence of waves reflected from boundaries in the time domain.

### S.1.1: Preliminaries and the background: the stationary QTBM.

The quantum transmitting boundary method (QTBM) was introduced by Lent and Kirkner [S1]; it consists in an elegant inclusion of the open boundary conditions into the stationary Schrödinger equation.

Hereafter we revisit the simplest example of the one-dimensional (1D) scattering system within the finite-difference approximation of the Hamiltonian on an equidistant grid with the spacing $\Delta x = a$:

$$
-J\,\Psi_{n-1} + E_n\,\Psi_n - J\,\Psi_{n+1} = E\,\Psi_n, \quad n \in [1, N]
\tag{S4}
$$

where $J$ is the hopping integral ($J = \hbar^2/(2\,m\,\Delta x^2)$, with $m$ being the effective mass, while $\Psi_n$ and $E_n = 2\,J + \Delta_n$ are the $n$-th wavefunction and the on-site energy, respectively ($\Delta_n$ is the on-site ”potential” energy). The lattice constant (the inter-site or grid spacing) $a$ is the unit length in the model. The system is connected to two ideal 1D contacts with $E_n = E_1$ in the left contact ($n \leq 0$) and $E_n = E_N$ in the right one ($n \geq N + 1$). In what follows, we assume that $E_1 = E_N = 2\,J$ and that the hopping integral $J$ is constant across the whole system, for simplicity.

Following Ref. [S1], OBCs are set at the boundaries of the simulation scattering domain ($n \in [1, N]$) by writing the wave functions of the system sites 1 and $N$ as combinations of forward ($a_n$) and backward ($b_n$) propagating waves:

$$\Psi_1 = a_1 + b_1, \qquad \Psi_N = a_N + b_N.$$

Within the ideal contacts (1D crystals) the wavefunction can be written as a sum of two counter-propagating plane waves with the wave vectors $\pm k$ ($k > 0$) that correspond to the energy $E(k) = E$ (which is assumed to be within the contacts energy bands). Then, the scattering system boundary wave functions $\Psi_1$ and $\Psi_N$ can be propagated one site to the left and right, respectively, giving the following result:

$$\Psi_0 = a_1\,e^{-i\,k\,\Delta x} + b_1\,e^{i\,k\,\Delta x}, \qquad \Psi_{N+1} = a_N\,e^{i\,k\,\Delta x} + b_N\,e^{-i\,k\,\Delta x}. \tag{S5}$$

Eliminating the unknowns $b_1$ and $a_N$ from Eqs. (S5) one obtains the following result for the remaining unknowns $a_1$ and $b_N$:

$$\begin{aligned} a_1 = C_0\,\Psi_0 + C_1\,\Psi_1, \\ b_N = C_N\,\Psi_N + C_{N+1}\,\Psi_{N+1}, \end{aligned} \tag{S6}$$

where

$$C_0 = C_{N+1} = \frac{i}{2\,\sin\,(k\,\Delta x)}, \quad C_1 = C_N = -\frac{i\,e^{i\,k\,\Delta x}}{2\,\sin\,(k\,\Delta x)}.$$

Adding Eqs. (S6) to Eqs. (S4), the sought Schrödinger equation with incorporated open boundary conditions is obtained:

$$\begin{array}{rcl} C_0\,\Psi_0 + C_1\,\Psi_1 & = & a_1 \\ -J\,\Psi_{n-1} + (E_n - E)\,\Psi_n - J\,\Psi_{n+1} & = & 0, \quad n \in [1, N] \\ C_N\,\Psi_N + C_{N+1}\,\Psi_{N+1} & = & b_N, \end{array} \tag{S7}$$

where $a_1$ is the amplitude of the wave incoming from the left and $b_N$ is that of the wave incoming from the right. Under the standard scattering conditions there is no wave incoming from the right, *i. e*, $b_N = 0$ and the amplitude of the excitation scattered wave $a_1$ is known (typically $a_1 = 1$). Eqs. (S7) constitute the stationary QTBM Schrödinger equation for the considered 1D system.

### S.1.2: The time-dependent quantum transmitting boundary method (TD-QTBM).

As can be seen from the above arguments put forward initially in Ref [S1], the QTBM relies on the possibility of the propagation of the wave function (corresponding to a certain energy) to the next or the previous ”site” within an ideal contact attached to the scattering system. Such a propagation is straightforward and *exact* in the stationary case, given that the wave function is a superpositions of two counter-propagating plane waves in an ideal contact. Here we address the time-dependent (TD) version of the QTBM and put forward some ideas allowing to generalize the QTBM to the TD-QTBM. To this end we address the same as above 1D model to demonstrate those ideas and the applicability and efficiency of the resulting method.

We consider the time-dependent Schrödinger equation:

$$i\,\hbar\dot{\Psi}_n(t) = -J\,\Psi_{n-1}(t) + E_n\,\Psi_n(t) - J\,\Psi_{n+1}(t), \quad n \in [1, N]\,, \tag{S8}$$

where all parameters are as in Eq. (S4).

Following the general idea of Lent and Kirkner [S1], in order to incorporate the open boundary conditions into the above equation, one should express the time dependent ”dangling” contact wave functions $\Psi_0(t)$ and $\Psi_{N+1}(t)$ in terms of the boundary ones: $\Psi_1(t)$ and $\Psi_N(t)$, respectively. To do so one should relate neighboring values of a

forward/backward propagating waves propagated one site forward/backwards, respectively. In the case of the non-dispersive systems, *i. e.* if the dispersion is linear in the contacts (as in the case of graphene and similar materials or that of the electromagnetic wave propagation) the sought relationship is straightforward:

$$\Psi_{n\pm1}^{(+)}(t) = \Psi_n^{(+)}(t \mp \Delta x/v_0), \quad \Psi_{n\pm1}^{(-)}(t) = \Psi_n^{(-)}(t \pm \Delta x/v_0), \tag{S9}$$

where the upper index $(\pm)$ indicates the forward/backward wave propagation direction.

However, within the finite-difference approximation (the typical tight-binding Hamiltonian) the dispersion $E(k)$ can be nonlinear, as in the simplest case of the equidistant 1D chain: $E(k) = 2\,J\,(1 - \cos ka)$, so the key propagation relationships between the adjacent contact/boundary wave functions should be treated differently. To the best of our knowledge, the sought propagation relationships can not be obtained in a closed form in the most general case. We show, nevertheless, that that can be done for well localized wave packets $f(x,t)$ defined as:

$$f(x,t) = \int \bar{f}(q)\, e^{i\,(k_0+q)\,(x-x_0)-i\,\omega(k_0+q)\,t}\, dq\,, \tag{S10}$$

where $k_0$ is the wave packet central wave vector (wave vectors are in units of $1/a$ and $\hbar = 1$ from now on), $\omega(k) \equiv E(k)$ is the dispersion, and $\bar{f}(q)$ is the shape function centered at $q = 0$ and characterized by the width $\sigma_k \ll 1$, while $x_0$ is the initial packet position. Unless otherwise states, we assume $x_0 = 0$ for compactness of the formulas (the general case of $x_0 \neq 0$ can be obtained by the straightforward substitution $x \mapsto x - x_0$).

Bearing in mind that for a well localized wave packets the range $|q| \lesssim \sigma_k \ll 1$ determines the value of the latter integral, we use the *exact* expansion of the dispersion relation about $k_0$ in the integrand:

$$\omega(k_0 + q) = \omega_0 + v_0 q + \Omega_p, \quad \Omega_p = \mathcal{O}(q^p),\; p \geq 2 \tag{S11}$$

where $\omega_0 = \omega(k_0)$ is the central frequency, $v_0 = \omega'(k_0)$ is the packet group velocity, and $\Omega_p$ is the remainder of the series. Then the wave packet can be rewritten as follows:

$$f(x,t) = e^{i\,\varphi(x,t)} \int \bar{f}(q)\, e^{i\,q\,(x-v_0 t)-i\,\Omega_p t}\, dq, \quad \varphi(x,t) \equiv k_0\, x - \omega_0\, t \tag{S12}$$

In order to obtain the propagation relationship we consider a wave packet propagated forward to $x + \Delta x$:

$$f(x + \Delta x, t) = \left( e^{i\,\varphi(x,t-\Delta t)} \int \bar{f}(q)\, e^{i\,q\,[x-v_0(t-\Delta t)]-i\,\Omega_p(t-\Delta\,t)}\, \exp\left(-i\,\Omega_p \Delta t\right)\, dq \right)\, e^{i\,\Delta\varphi}\,, \tag{S13}$$

where $\Delta t = \Delta x/v_0$ and $\Delta\varphi = k_0\,\Delta x - \omega_0\,\Delta t$. It is the last exponential factor in the integrand, *i. e.* $\exp\left(-i\,\Omega_p \Delta t\right)$, which is preventing one from expressing exactly the above result in the parentheses in terms of the time delayed wave packet $f(x, t - \Delta t)$, as in the case of the non-dispersive propagation. However, if the pulse is well localized in the $k$-space, the value of the series remainder is small within the range $|q| \lesssim \sigma_k \ll 1$ and the factor can be approximated as $\exp\left(-i\,\Omega_p \Delta t\right) \approx 1 - i\,\Omega_p \Delta t$, so one obtains the following approximate relationship:

$$f(x + \Delta x, t) \approx f(x, t - \Delta t)\; e^{i\,\Delta\varphi} + \Delta f_p(x, t, \Delta x), \tag{S14}$$

where $\Delta f_p(x, t, \Delta x)$ is the first order (in $\Omega_p$) correction term given by:

$$\Delta f_p(x, t, \Delta x) = \left( e^{i\,\varphi(x,t-\Delta t)} \int \bar{f}(q)\, e^{i\,q\,[x-v_0(t-\Delta t)]-i\,\Omega_p(t-\Delta\,t)}\, \Omega_p\; dq \right)\, e^{i\,\Delta\varphi}\,. \tag{S15}$$

Comparing integrals in Eq. (S15) and Eq. (S12) one can see the straightforward *exact* relationship:

$$\int \bar{f}(q)\, e^{i\,q\,(x-v_0 t)-i\,\Omega_p t}\; \Omega_p\, dq = \left[ i\,\Delta x\, \frac{\partial}{\partial\,x} + i\,\Delta t\, \frac{\partial}{\partial\,t} \right] \int \bar{f}(q)\, e^{i\,q\,(x-v_0 t)-i\,\Omega_p t}\; dq\,, \tag{S16}$$

where we assume that all the convergence requirements are met, in which case the latter equation yields the following propagation relationship for a wave packet centered at $k_0 > 0$ propagated forward by $\Delta x > 0$:

$$\begin{aligned} f(x + \Delta x, t) \approx{} & f(x, t - \Delta t)\; e^{i\,\Delta\varphi} + \\ & + \left( \frac{\partial\, f(x, t - \Delta t)}{\partial\,x} \Delta x + \frac{\partial\, f(x, t - \Delta t)}{\partial\,t} \Delta t - i\, f(x, t - \Delta t)\, \Delta\varphi \right). \end{aligned} \tag{S17}$$

while for a wave packet centered at $-k_0 < 0$ propagated backwards by $\Delta x > 0$ we obtain:

$$
\begin{aligned}
f(x - \Delta x, t) \approx{} & f(x, t - \Delta t)\; e^{i\,\Delta\varphi} + \\
& + \left( -\frac{\partial\, f(x, t - \Delta t)}{\partial\, x} \Delta x + \frac{\partial\, f(x, t - \Delta t)}{\partial\, t} \Delta t - i\, f(x, t - \Delta t)\, \Delta\varphi \right).
\end{aligned}
\tag{S18}
$$

The propagation relationships Eq. (S17, S18) constitute the time dependent open boundary conditions (TD-OBC) for forward/backward propagating waves at $x$, assuming $\Delta x$ is the space discretization. The first term in the right-hand sides of Eq. (S17, S18) is the 0-th order approximation while the rest of terms in parenthesis give the first order correction (in $\Omega_p$). Eqs. (S17, S18) are generic relationships as they does not depend on the shape of the wave packet; the only requirement for the latter is that it is well localized: $\sigma_k a \ll 1$. Higher order corrections can be constructed straightforwardly in the similar way; those would involve higher order derivatives of the time delayed wave packet $f(x, t - \Delta t)$. We estimate the accuracy of various corrections below.

Here we present the discrete version of Eq. (S17,S18) relevant for TD-OBCs for a scattering 1D system of $N$ sites under the standard scattering condition: a known wave incoming from the left and unknown reflected and transmitted waves while there is no wave incoming from the right. In order to incorporate the open boundary conditions into the time-dependent Eq. (S8) in a similar way as in the case of the stationary system: the "dangling" wave functions $\Psi_0(t)$ and $\Psi_{N+1}(t)$ should be decimated from Eq. (S8). The elimination of $\Psi_{N+1}(t)$ is quite straightforward given that it contains only the forward propagating wave, so it can be propagated backwards according to Eq. (S17):

$$
\Psi_{N+1}(t) \approx \Psi_N(t - \Delta t)\; e^{i\,\Delta\varphi} + \left( [\Psi_N(t - \Delta t) - \Psi_{N-1}(t - \Delta t)] + \dot{\Psi}_N(t - \Delta t)\, \Delta t - i\, \Psi_N(t - \Delta t)\, \Delta\varphi \right), \tag{S19}
$$

where the spacial derivative (the term in the square brackets) is constructed using the wave functions of the scattering system:

$$
\Psi'_N(t - \Delta t) \equiv \left. \frac{\partial\, \Psi(x, t - \Delta t)}{\partial\, x} \right|_{x=N} \approx \frac{\Psi_N(t - \Delta t) - \Psi_{N-1}(t - \Delta t)}{\Delta x} \tag{S20}
$$

On the other hand, the wave function in the left input contact/port $\Psi_0(t)$ can be expressed as the superposition of the two counter-propagating waves:

$$
\Psi_0(t) = A_0(t) + \big( \Psi_0(t) - A_0(t) \big) = A_0(t) + \overleftarrow{\Psi}_0(t), \quad \overleftarrow{\Psi}_n(t) \equiv \Psi_n(t) - A_n(t),
$$

where $A_n(t)$ is a *known* excitation wave incoming from the left (at the $n$-th site, $n \leq 1$) and $\overleftarrow{\Psi}_n(t)$ is the backward propagating reflected wave which can be propagated one site forward using Eq. (S18), yielding:

$$
\overleftarrow{\Psi}_0(t) \approx \overleftarrow{\Psi}_1(t - \Delta t)\; e^{i\,\Delta\varphi} - \overleftarrow{\Psi}'_1(t - \Delta t)\, \Delta x + \dot{\overleftarrow{\Psi}}_1(t - \Delta t)\, \Delta t - i\, \overleftarrow{\Psi}_1(t - \Delta t)\, \Delta\varphi\,,
$$

which we rewrite using the approximation $\Psi'_1(t - \Delta t)\, \Delta x \approx \Psi_2(t - \Delta t) - \Psi_1(t - \Delta t)$ as in Eqs. (S19, S20):

$$
\begin{aligned}
\Psi_0(t) \approx{} & A_0(t) + (\Psi_1(t - \Delta t) - A_1(t - \Delta t))\; e^{i\,\Delta\varphi} \\
& + \left( [\Psi_1(t - \Delta t) - \Psi_2(t - \Delta t)] + \dot{\Psi}_1(t - \Delta t)\, \Delta t - i\, \Psi_1(t - \Delta t)\, \Delta\varphi \right) \\
& - \left( -A'_1(t - \Delta t)\, \Delta x + \dot{A}_1(t - \Delta t)\, \Delta t - i\, A_1(t - \Delta t)\, \Delta\varphi \right),
\end{aligned}
\tag{S21}
$$

where the remaining spacial derivative can also be substituted by $A'_1(t - \Delta t)\, \Delta x \approx A_2(t - \Delta t) - A_1(t - \Delta t)$ if needed. Often even the first order correction $\Delta f_p(x, t, \Delta x)$ can be neglected (see below). Under such a condition, only the 0-th order term is kept in Eqs. (S17, S18), so they reduce to

$$
f(x + \Delta x, t) \approx f(x, t - \Delta t)\; e^{i\,\Delta\varphi}, \tag{S22}
$$

$$
f(x - \Delta x, t) \approx f(x, t - \Delta t)\; e^{i\,\Delta\varphi}. \tag{S23}
$$

for the forward/backward propagating waves respectively, and the discrete boundary conditions simplify to:

$$
\Psi_0(t) \approx A_0(t) + (\Psi_1(t - \Delta t) - A_1(t - \Delta t))\; e^{i\,\Delta\varphi}, \tag{S24}
$$

$$
\Psi_{N+1}(t) \approx \Psi_N(t - \Delta t)\; e^{i\,\Delta\varphi}. \tag{S25}
$$

Substituting Eqs. (S24, S25) into Eq. (S8) gives the sought Schrödinger equation with the incorporated TD-OBCs:

$$
\begin{aligned}
i\,\dot{\Psi}_1(t) &= -J\,\Psi_2(t) + E_1\,\Psi_1(t) - J\,\left[A_0(t) + \left(\Psi_1(t-\Delta t) - A_1(t-\Delta t)\right) e^{i\,\Delta\varphi}\right] \\
i\,\dot{\Psi}_n(t) &= -J\,\Psi_{n-1}(t) + E_n\,\Psi_n(t) - J\,\Psi_{n+1}(t), \qquad n \in [2, N-1] \\
i\,\dot{\Psi}_N(t) &= -J\,\Psi_{N-1}(t) + E_N\,\Psi_N(t) - J\,\left[\Psi_N(t-\Delta t)\,e^{i\,\Delta\varphi}\right].
\end{aligned}
\tag{S26}
$$

Given that the considered wave packets Eq. (S12) have the overall oscillating factor $\exp(-i\,\omega_0\,t)$, the system Eq. (S26) can be written in terms of the wave function and wave packet amplitudes $\psi_n(t)$ and $a_n(t)$:

$$
\begin{aligned}
i\,\dot{\psi}_1(t) &= -J\,\psi_2(t) + \Delta_1\,\psi_1(t) - J\,\left[a_0(t) + \left(\psi_1(t-\Delta t) - a_1(t-\Delta t)\right) e^{i\,\Delta\varphi}\right] \\
i\,\dot{\psi}_n(t) &= -J\,\psi_{n-1}(t) + \Delta_n\,\psi_n(t) - J\,\psi_{n+1}(t), \qquad n \in [2, N-1] \\
i\,\dot{\psi}_N(t) &= -J\,\psi_{N-1}(t) + \Delta_N\,\psi_N(t) - J\,\left[\psi_N(t-\Delta t)\,e^{i\,\Delta\varphi}\right].
\end{aligned}
\tag{S27}
$$

where $\Delta_n = E_n - \omega_0$, $\Delta\varphi = k_0, \Delta x$, and the amplitudes are defined as $\Psi_n(t) = \psi_n(t)\,e^{-i\,\omega_0\,t}$ and $A_n(t) = a_n(t)\,e^{-i\,\omega_0\,t}$ and $\Delta\varphi = k_0 \Delta x$. Such a separation of the rapidly oscillating factor in the solution improves the efficiency of numerical integration.

In the paper we have addressed the special case of a wave packets centered at the center of the 1D band where $k_0 = \pi/2$ and $\omega_0 = 2\,J$. As we have mentioned above, given that $\omega''(k_0 = \pi/2) = 0$ in this case, the remainder $\Omega_p$ in Eqs (S11, S15)) is of the third order ($p = 3$), making the propagation relationships Eqs. (S19) more accurate than in the most general case. Also, $E_n = 2\,J$ so $\Delta_n = 0$ in the channel. It is then the matter of a straightforward comparison to figure out that the first and the last equations in Eq. (S27) is the same as those in Eq. (S1), *i. e.*, Eq (1) of the paper (with the corresponding change of indices).

Eqs. (S26) or (S27) constitute the simplified TD-QTBM Schrödinger equations for the considered 1D model system. Incorporation of a more accurate TD-OBCs consists in replacing the simplified terms in square brackets in Eq. (S26, S27) by their full versions given by Eq. (S21) and Eq. (S19). Further generalizations to higher dimensionalities, lattice types, number of bands, number of input/output contacts/ports, etc. can be somewhat algebraically tedious but straightforward (see, *e. g.*, Refs. [S2–S7] and references therein for the QTBM examples). The key ingredient of the TD-QTBM would always be the same: the propagation of a wave packet to the next/previous adjacent grid/lattice site within an ideal contact is almost linear, yielding key relationships analogous to Eqs. (S24, S25). If a better accuracy of the analytical propagation is required, one could always add a correction term analogous to those in Eqs. (S19, S21).

Finally we note that the TD-QTBM Eqs. (S26) is a set of delay differential equations; they require the initial conditions with history in the form of known wave functions $\Psi_n(t),\ t \in [-\Delta t, 0]$, which are usually quite straightforward to provide. Also, standard methods of numerical integration of such time-delay systems are readily available. Despite those additional technical complications, the advantage of substantial reduction of the number of equations to solve, which the TD-QTBM is offering, is typically much greater than the drawback of solving somewhat more complicated set of equations. In the particular case addressed in our paper, the usage of the TD-QTBM was extremely efficient as we had to integrate only 5 time-delay differential equations instead of about 2000 ones if the ”full” system had to be addressed.

### S.1.3: On the accuracy of the propagation relationships for $\Delta x = a$.

The accuracy of Eqs. (S22, S23) can be estimated by considering the order of the correction term $\Delta f_p(x, t, \Delta x)$ in which we preserve only the lowest order contribution to the dispersion series remainder $\Omega_p$:

$$
\Omega_p\,\Delta t \approx \beta_p\,q^p\,\Delta x, \quad \beta_p = \frac{\omega^{(p)}(k_0)}{v_0\,p!}, \quad p \geq 2,
$$

so that the correction term is:

$$
\Delta f_p(x, t, \Delta x) \approx -i\,\beta_p\,\Delta x\,e^{i\,\varphi(x, t-\Delta t)} \int \bar{f}(q)\,e^{i\,q\,[\,x - v_0(t-\Delta t)\,]}\,q^p\,dq\,. \tag{S28}
$$

To obtain TD-OBCs one has to address the case of one site displacement $\Delta x = a$; it is then a matter of some algebra to estimate the magnitude of the later term for a well localized wave packet with $\sigma_k a \ll 1$ and $p = 2$:

$$
\Delta f_2(x, t, \Delta x) = \mathcal{O}(\sigma_k^2\,a^2), \tag{S29}
$$

where we explicitly use the lattice constant $a$ for clarity. Recall that the accuracy of the finite difference approximation of the Hamiltonian Eq. (S4) is $\mathcal{O}(a^2)$[S8]. The additional factor $\mathcal{O}(\sigma_k^2) \ll 1$ in the latter estimate makes the correction term negligible, supporting the applicability of the simplified propagation relationships Eq. (S22, S23).

On the other hand, if $\beta_2 = 0$ implying $\Delta f_2(x, t, \Delta x) = 0$ as in the case of a pulse centered at the center of the 1D contact energy band (for $k_0 = \pi/2$) the third order term is the first non-vanishing one and:

$$\Delta f_3(x, t, \Delta x) = \mathcal{O}(\sigma_k\, X)\, \mathcal{O}(\sigma_k^3\, a^3), \quad X = x - v_0(t - \Delta t), \tag{S30}$$

where $X \lesssim 1/\sigma_k$ within the pulse. The above estimates of the correction terms are made for a shape function $\bar{f}(q)$ normalized to unity, so they determine also the precision of the propagation relationships. In the next section we analyze the accuracy of Eq. (S22, S23) numerically to demonstrate their applicability.

### S.1.3: On the accuracy of the extended propagation relationships ($\Delta x \gg a$).

In this section we demonstrate that the analytical Eqs. (S14, S28) are accurate enough and can be used in the real-world applications as well as back up our proposed dynamical open boundary conditions and the TD-QTBM itself. To do so, first, we consider these equations in more detail and for larger displacements $\Delta x \gg a$:

$$f(x + \Delta x, t) \approx f(x, t - \Delta t)\; e^{i\, k_0 \Delta x - i\, \omega_0 \Delta t} + \Delta f_p(x, t, \Delta x), \tag{S31}$$

$$\Delta f_p(x, t, \Delta x) = -i\, \beta_p\, \Delta x\, e^{i\, k_0\, (x - x_0 + \Delta x) - i\, \omega_0\, t} \int \bar{f}(q)\, e^{i\, q\, [\, x - x_0 - v_0(t - \Delta t)\, ]}\, q^p\, dq\,, \tag{S32}$$

where we do not assume a short range propagation by $\Delta x \sim a$ as before and use the initial wave packet position $x_0$ explicitly. Here, the only requirement for the displacement $\Delta x \gg a$ is the validity of the expansion $\exp\left(-i\, \beta_p\, q^p \Delta x\right) \approx 1 - i\, \beta_p\, q^p \Delta x$ in Eq. (S13), *i. e.* the condition $\beta_p\, \sigma_k^n\, \Delta x \ll 1$. In order to get more quantitative results we need to specify also the shape function which we take to be Gaussian:

$$\bar{f}(q) = \frac{A}{\sqrt{2\pi}\sigma_k}\, e^{-\frac{q^2}{2\, \sigma_k^2}}\,,$$

where $A$ is the amplitude factor (we consider a normalized pulse in this section, *i. e.* $A = 1$). In the case of a Gaussian wave packet the second order term in the dispersion, $\omega''(k_0)\, q^2/2$, can be treated exactly yielding the well known renormalization of the variance of the packet in the coordinate space: $\sigma_x^2 = \sigma_k^{-2} + i\, a^2\, \omega''(k_0)\, t$. The third order correction $\Delta f_3(x, t, \Delta x)$ can also be evaluated exactly:

$$\Delta f_3(x, t, \Delta x) = \frac{\omega^{(3)}(k_0)\, \Delta x\, \tilde{\sigma}_k^4}{6\, \omega'(k_0)}\; \exp\left(-\frac{1}{2}\, \tilde{\sigma}_k^2\, X^2\right) X \left(3 - \tilde{\sigma}_k^2\, X^2\right)\, e^{i\, k_0\, (x - x_0 + \Delta x) - i\, \omega_0\, t}\,, \tag{S33}$$

where $\tilde{\sigma}_k^2 = \left(\sigma_k^{-2} - i\, \omega''(k_0)\, t\right)^{-1}$ is the renormalized variance and $X = x - x_0 - v_0(t - \Delta t)$ is the delayed phase with the time delay $\Delta t = \Delta x/v_0$.

Hereafter we consider the wave packet amplitudes, so exponential phase factors $e^{-i\, \omega_0\, \Delta t}$ and $e^{-i\, \omega_0\, t}$ are dropped in Eqs. (S31-S33). If a wave packet is centered at $k_0 = \pi/2$ then $\beta_2 = 0$ and the third order correction Eq. (S33) is the first non-vanishing one with $\tilde{\sigma}_k = \sigma_k$; the *precision* of the term $\Delta f_3(x, t, \Delta x)$ is then $\mathcal{O}(\sigma_k^2\, a^2)$. Below we address the latter case numerically and discuss the accuracy of the propagation relationships. To this end, we consider the propagation of the Gaussian wave packet amplitude $a_n(t)$ in an ideal 1D chain, which can be obtained exactly:

$$a_n(t) = \frac{2\, \pi}{N}\, \sum_k\, \bar{f}(k - k_0)\, e^{i\, k\, (n - n_0) - i\, [\omega(k) - \omega_0]\, t}, \quad k = \frac{2\, \pi\, m}{N}, \quad m \in [0, N - 1]\,, \tag{S34}$$

where $N$ is the length of the modeled chain and $n_0$ is the initial position of the center of the packet. The usage of Eq. (S34) in the real-world applications is very inefficient as it requires the evaluation of a sum of oscillating functions for each position and/or time. However, Eq. (S34) is exact, for which reason we use it as the reference solution to check the accuracy of other ways of propagation of the following *initially* Gaussian packet:

$$\psi_n(0) = f(n, 0) = a_n(0) = A\, \exp\left[-\frac{(n - n_0)^2}{2\, \sigma_x^2}\right] e^{i\, k_0\, n}\,, \tag{S35}$$

where $\sigma_x = 1/\sigma_k \gg 1$ is the initial standard deviation of the packet in the real space. We use the notation $\psi_n(t)$ and $f(n,t)$ for the numerically and analytically propagated packets, respectively, while $a_n(t)$ is the exact solution. So, on the one hand, we solve numerically the following Schrödinger equation:

$$i\,\dot{\psi}_n(t) = -J\,\psi_{n-1}(t) - J\,\psi_{n+1}(t), \quad n \in [1,N]\,, \quad \psi_0(t) = \psi_{N+1}(t) = 0\,. \tag{S36}$$

with the initial condition Eq. (S35) to propagate the wave packet $\psi_n(t)$ with $\sigma_x = 100$ in a 1D regular chain of $N = 2001$ sites from the initial position $n_0 = 600$ to the final position $n_0 + \Delta n$ where $\Delta n = 700$, which corresponds to the final time $\Delta t = \Delta n/v_0$. On the other hand, using Eqs. (S31,S33) we propagate the same initial wave packet $f(n,0)$ analytically to obtain $f(n,\Delta t)$.

In order to compare the two approximate results to the exact one Eq. (S34), we plot in Fig. S1 the following amplitudes differences at $t = \Delta t = \Delta x/v_0$:

$$\Delta\psi(n,\Delta t) = |\psi_n(\Delta t) - a_n(\Delta t)|, \quad \Delta f_3(n,\Delta t) = |f(n,0)\; e^{i\,k_0\Delta n} + \Delta f_3(n,\Delta t,\Delta x) - a_n(\Delta t)|,$$

where the index 3 is used to indicate the order of the correction term Eq (S33). The red curve shows $\Delta\psi(n,\Delta t)$ calculated numerically with the *standard/default* accuracy and precision typically used by modern software, that is the half of the machine precision, *i. e.* $10^{-8}$. Dashed black curve shows the analytical result $\Delta f_3(n,\Delta t)$, suggesting that the analytical propagation works even better than the standard numerical one for such a displacement $\Delta n = 7\sigma_x$. The solid green line shows $\Delta\psi(n,\Delta t)$ calculated with the extended accuracy and precision of $10^{-9}$, showing good agreement with the analytical result. We conclude therefore that the corrected analytical propagation can work even better than the standard numerical calculation for relevant propagation distances/times.

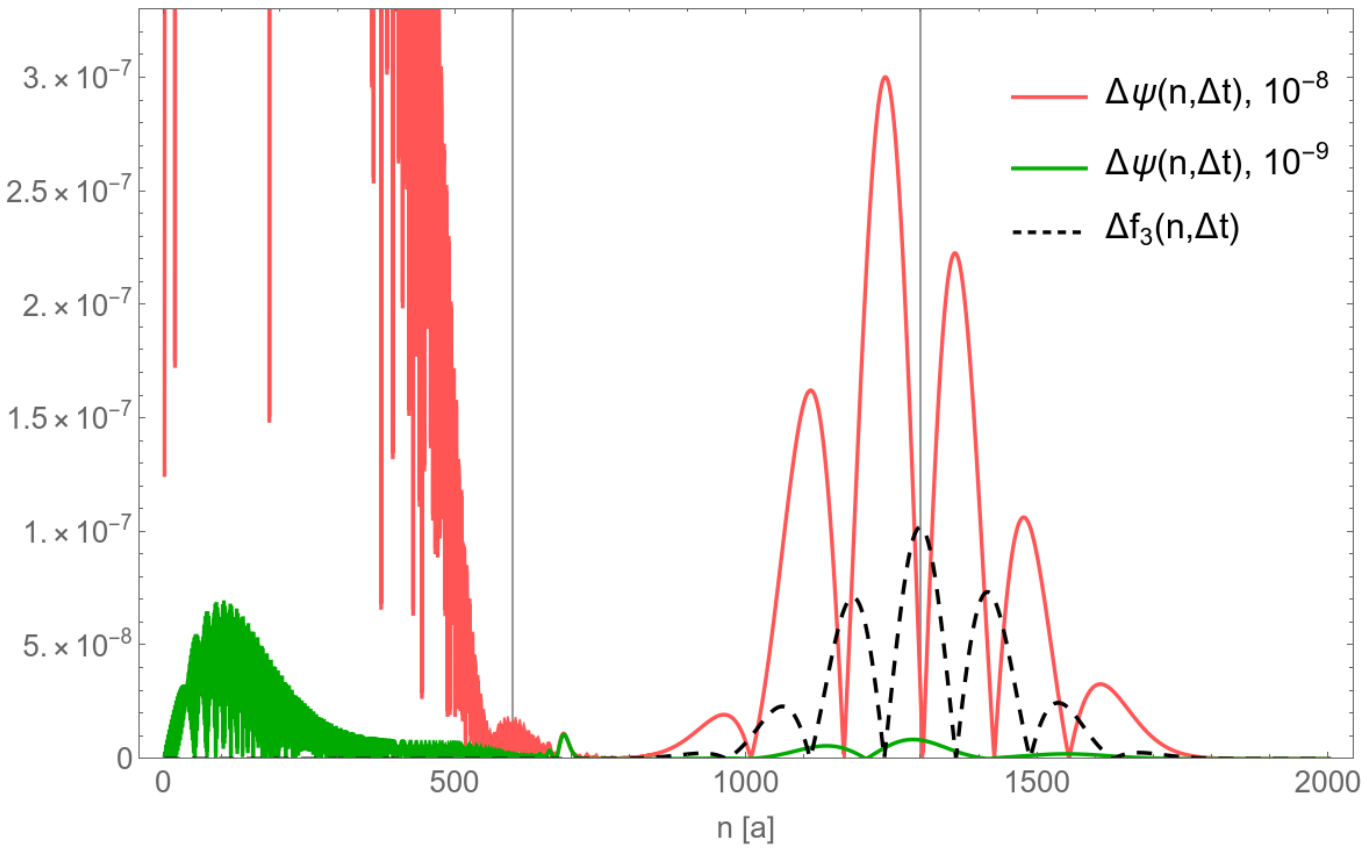


FIG. S1. Accuracy of the wave packet propagation at $t = \Delta t = a\,\Delta n/v_0$ for $\Delta n = 700$ (vertical grid lines give the initial and final wave packet positions). Solid red and green lines show the differences $\Delta\psi(n,\Delta t)$ of the wave packet propagated numerically (with the accuracy and precision of $10^{-8}$ and $10^{-9}$ respectively) from the exact one, dashed black line gives the difference $\Delta f_3(n,\Delta t)$ of the analytically propagated wave packet from the exact one (see text for more details).

### S.1.3: On the accuracy of the TD-OBCs (a numerical example).

Finally, we address the applicability of our proposed dynamical open boundary conditions and, therefore, the TD-QTBM itself in a more quantitative way: within the same conditions as above we consider the wave packet propagated by $\Delta n = 1$, which is relevant for the TD-OBC. In Fig. S2 the red curve shows $\Delta\psi(n,\Delta t)$ calculated numerically with the *standard/default* accuracy and precision of $10^{-8}$ as above. Dotted black curve shows $\Delta f_0(n,\Delta t) = |f(n,0)\; e^{i\,k_0\Delta n} - a_n(\Delta t)|$, that is the difference of the linearly propagated packet (without the third order correction) and the exact one. The figure shows that the simple linear propagation formula gives the result which is on the same order of magnitude as the standard numerical result for one site propagation. However, if a better accuracy is required, the analytical third order correction can be taken into account, which improves the accuracy of the analytical result by orders of magnitude, as demonstrated by the dashed line giving the corrected $\Delta f_3(n,\Delta t)$. Finally, the solid purple line shows the difference $\Delta\psi(n,\Delta t)$ numerically calculated with the extended accuracy and precision of $10^{-12}$, showing good agreement with the analytical result $\Delta f_3(n,\Delta t)$.

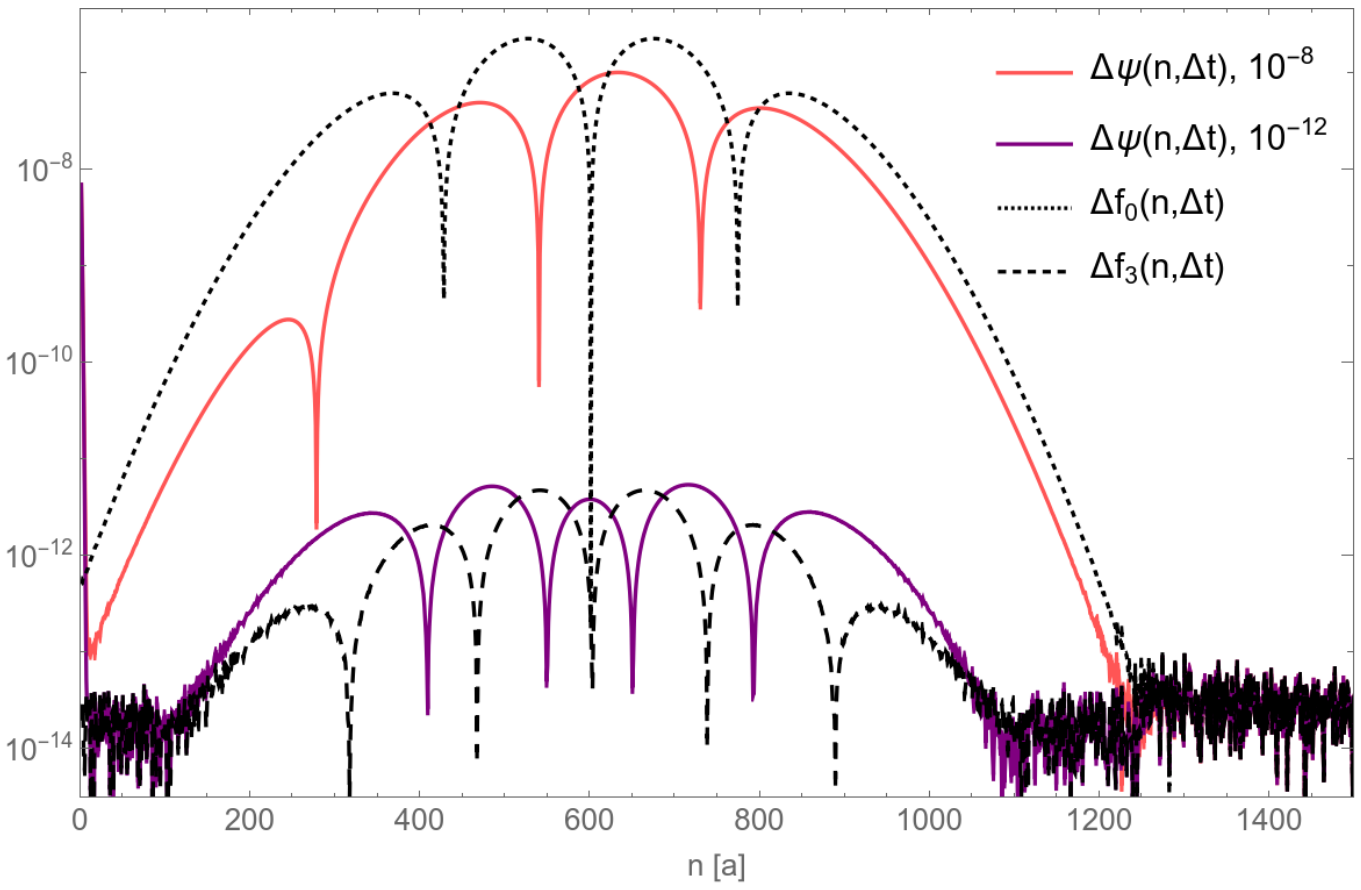


FIG. S2. Accuracy of the wave packet propagation one site forward, *i. e.* by $\Delta n = 1$, at $t = \Delta t = a/v_0$. Solid red and purple lines show the differences $\Delta\psi(n, \Delta t)$ calculated with the accuracy and precision of the numerical propagation of $10^{-8}$ and $10^{-12}$ respectively (indicated in the figure). Dotted and dashed black lines give the differences $\Delta f_0(n, \Delta t)$ and $\Delta f_3(n, \Delta t)$ of the wave packet analytically propagated without and with the third order correction from the exact one (see text for more details).

We conclude therefore that the simple linear propagation Eqs. (S22, S23) can be used to construct the TD-OBCs and therefore the TD-QTBM under the standard accuracy requirements, while the corrected analytical formulas Eqs. (S14, S28) can work orders of magnitude better should a higher accuracy be required. Corrections can be necessary for either narrower pulses or, possibly, if the reflected/transmitted pulses acquire additional structure, *i. e.* their amplitudes are not as smooth functions as that describing the incident pulse.

---


* Corresponding author: a.malyshev@fis.ucm.es


\fi

\end{document}